\documentclass[compsoc,conference,a4paper,10pt,times]{IEEEtran}
\IEEEoverridecommandlockouts
\newif\ifanonymous
\anonymousfalse
\newif\ifdraft
\draftfalse

\usepackage[colorlinks=true,urlcolor=black]{hyperref}
\usepackage{xcolor}

\usepackage{amsmath,amssymb,amsthm,mathpartir,dsfont}

\usepackage{iris}

\usepackage[capitalise,noabbrev]{cleveref}
\usepackage{aliascnt}

\newcommand{\bone}{\mathds{1}}

\newcommand{\vf}[1]{\mathit{#1}}
\newcommand{\cf}[1]{\mathsf{#1}}
\newcommand{\tf}[1]{\mathtt{#1}}

\renewcommand{\DH}{\cf{DH}}
\newcommand{\X}{\cf{X}}

\newcommand*{\DERIVEKEY}{\cf{derive\_key}}
\newcommand*{\deriveKey}[1]{\DERIVEKEY\,#1}

\newcommand*{\EXPPRED}{\cf{exp\_pred}}
\newcommand*{\expPred}[2]{\EXPPRED\;{#1}\;{#2}}

\DeclareMathOperator{\hashPred}{\cf{hash\_pred}}

\DeclareMathOperator{\dhPred}{\cf{dh\_pred}}

\newcommand*{\TERMTOKEN}{\cf{token}}

\newcommand*{\termToken}[2]{\TERMTOKEN\,{#1}\,{#2}}

\newcommand*{\PUBLIC}{\cf{public}}

\newcommand*{\COMPROMISED}{\cf{compromised}}

\newcommand*{\SECRET}{\cf{secret}}

\newcommand*{\public}[1]{\PUBLIC\;{#1}}

\NewDocumentCommand\secret{O{} m}%
  {\SECRET_{#1}\spac{#2}}

\DeclareMathOperator{\Some}{\cf{Some}}

\DeclareMathOperator{\None}{\cf{None}}

\DeclareMathOperator{\bases}{\cf{bases}}
\DeclareMathOperator{\vars}{\cf{vars}}
\DeclareMathOperator{\Init}{\cf{Init}}
\DeclareMathOperator{\Resp}{\cf{Resp}}

\makeatletter
\newcommand*{\newnote}[3]{%
  \DeclareRobustCommand{#1}[1]{%
    \ifdraft
      \textcolor{#2}{[#3: ##1]}%
    \else
      \@bsphack\@esphack
    \fi}}
\makeatother
\newnote{\aaa}{blue}{AAA}
\newnote{\mg}{teal}{MG}
\newnote{\aja}{magenta}{AJA}

\newcommand{\MAKEFILE}{\cf{make\_file}}

\DeclareMathOperator{\base}{\cf{base}}
\DeclareMathOperator{\exps}{\cf{exps}}

\DeclareMathOperator{\app}{\mathbin{+\!\!+}}
\DeclareMathOperator{\sort}{\cf{sort}}

\makeatletter
\newcommand{\newsharedtheorem}[2]{%
  \newaliascnt{#1}{theorem}%
  \newtheorem{#1}[#1]{#2}%
  \aliascntresetthe{#1}%
  \@addtoreset{#1}{section}}
\makeatother

\theoremstyle{plain}

\newsharedtheorem{lemma}{Lemma}
\newsharedtheorem{proposition}{Proposition}
\newsharedtheorem{fact}{Fact}
\newsharedtheorem{claim}{Claim}
\newsharedtheorem{corollary}{Corollary}
\newsharedtheorem{convention}{Convention}
\newsharedtheorem{conjecture}{Need-to-Check}

\theoremstyle{definition}
\newsharedtheorem{definition}{Definition}
\newsharedtheorem{example}{Example}
\newsharedtheorem{counterexample}{Counterexample}

\theoremstyle{remark}
\newsharedtheorem{remark}{Remark}

\usepackage{cite}

\ifCLASSINFOpdf
\else
\fi

\usepackage{tikz}
\usetikzlibrary{arrows.meta,positioning,shapes,calc}
\usepackage{tikz-cd}

\newcommand*{\hl}[1]{\colorbox{gray!20}{$\displaystyle #1$}}
\newcommand*{\INITIATOR}{\cf{initiator}}
\newcommand*{\HMQVKEY}{\cf{hmqv\_key}}
\newcommand*{\hmqvKey}[1]{\HMQVKEY\;{#1}}
\newcommand*{\HMQVCTX}{\cf{hmqv\_ctx}}
\newcommand*{\HMQVPRED}{\cf{hmqv\_pred}}
\newcommand*{\hmqvPred}[2]{\HMQVPRED\;{#1}\;{#2}}
\newcommand*{\SESSION}{\cf{session}}
\newcommand*{\Session}[3]{\SESSION\;{#1}\;{#2}\;{#3}}
\newcommand*{\hmqvCompromised}[2]{\COMPROMISED\;{#1}\;{#2}}

\newcommand*{\opSession}[4]{\SESSION\;{#1}\;{#2}\;{#3}\;{#4}}
\newcommand*{\IMPERSONABLE}{\cf{impersonable}}
\newcommand*{\impersonable}[1]{\IMPERSONABLE\;{#1}}
\newcommand*{\FILESECRET}{\cf{file\_secret}}
\newcommand*{\fileSecret}[1]{\FILESECRET\;{#1}}

\begin{document}
\title{Compositional Symbolic Reasoning for Diffie--Hellman Group Operations}

\ifanonymous
\else
\author{\IEEEauthorblockN{
    Eloise Christian,
    Lyx Huston, \\
    Tejas Gadwalkar \\ and
    Arthur Azevedo de Amorim
  }
  \IEEEauthorblockA{Rochester Institute of Technology, USA}
  \and
  \IEEEauthorblockN{Edward V. Zieglar Jr.}
  \IEEEauthorblockA{National Security Agency, USA}
}
\fi

\maketitle

\begin{abstract}
  Automated symbolic analyzers have had great success in verifying protocol
  security, but faithfully modeling the underlying cryptographic primitives
  remains a challenge.  In particular, Diffie--Hellman key exchange and related
  protocols employ operations such as exponentiation, multiplication and
  inverses, whose analysis might be unsupported by these tools or lead to
  scalability issues.

  In this paper, we take a different approach, showing how to reason about
  Diffie--Hellman terms with an \emph{interactive protocol logic}, which checks
  correctness proofs supplied by a user rather than attempting to prove such
  properties by itself.  We extend \emph{Cryptis}, a recent protocol logic built
  on the Rocq prover, with operations modeling multiplication and inverses in
  the group of exponents and in the Diffie--Hellman group, subject to standard
  equational laws.  We define a set of sufficient conditions that guarantee that
  terms with these operations can be sent over the network safely, without
  compromising protocol security.
  Our approach is foundational: the equational laws of term operations and our
  safety conditions can be proved from first principles inside a proof
  assistant, leading to a small trusted computing base (TCB).  Moreover, it
  enables \emph{compositional} verification, where each protocol can be checked
  by combining independently verified components.
  We demonstrate our approach by providing the first machine-checked symbolic
  proof of security for the HMQV and OPAQUE protocols. Our OPAQUE proof is the
  first to model its oblivious pseudo-random function sub-protocol concretely,
  in terms of Diffie--Hellman operations rather than an abstract primitive.
\end{abstract}

\IEEEpeerreviewmaketitle

\section{Introduction}
\label{sec:introduction}

The field of computer-aided cryptography~\cite{BarbosaBBBCLP21} has had a
significant impact over the last 20 years.  Several tools have been developed to
assist protocol designers and cryptographers in mathematically analyzing
cryptographic constructions and attempting to prove their security. In particular, \emph{automated symbolic analyzers} such as
ProVerif~\cite{blanchet2016proverif} and Tamarin~\cite{MeierSCB13} have been
quite successful at analyzing large protocol designs.  The standardization
effort for TLS 1.3, for example, was conducted side-by-side with formal analyses
of the intermediate drafts performed by such tools.  These analyses have led to
the discovery of several bugs in the working drafts~\cite{BhargavanBK17,
  CremersHHSM17}, which were fixed before the final standard was released.

Such symbolic analyzers are based on the Dolev--Yao model of
cryptography~\cite{DolevY83}, where messages are represented as elements of some
abstract algebra whose operations behave perfectly.  For
example, in the Dolev--Yao model, it is impossible for an attacker to guess a
secret decryption key out of thin air.  Though this means that symbolic
analyzers are incapable of ruling out attacks that exploit the concrete
representation of messages, this allows them to focus on design flaws that do
not depend on how primitives are implemented, thus enabling the repair of
several practical protocols.

Though convenient, current automated tools suffer from two important drawbacks.
First, they have limited support for \emph{user guidance}.  Checking security
automatically requires sophisticated algorithms that are not always
guaranteed to terminate, which means that handling real-world protocols can
require machines with large computing power and memory~\cite{BhargavanBK17}. For
example, a ProVerif analysis of the Signal protocol required 29 hours to handle
its ratcheting sub-protocol~\cite{KobeissiBB17}.  Another limitation is that
these tools have a relatively large trusted computing base (TCB): getting such
analyses to run in reasonable time requires complex algorithms that can be easy
to get wrong~\cite{Kobeissi26}.

These limitations have motivated researchers to explore semi-automated
techniques for protocol analysis that can leverage user guidance to improve
analysis time or have a smaller TCB compared to industrial-strength, automated
protocol analyzers~\cite{BhargavanBDHKSW21,ArquintSM023,AmorimAG26}.  Rather
than proving security on their own, these tools require users to provide
extensive annotations or proof scripts to guide the checking process.  Though
laborious, this input leads to faster and more scalable checking. In particular,
\emph{Cryptis}~\cite{AmorimAG26} is a program logic that supports scalable,
compositional verification of cryptographic protocols by leveraging features of
modern separation logics such as ghost state and invariants. It is implemented
as a library for the Rocq proof assistant~\cite{Rocq} and built on top of the
Iris separation-logic framework~\cite{JungKJBBD18}.  One of its main features is
allowing protocol proofs to be composed with other types of reasoning about
challenging general-purpose programming features, such as dynamic mutable state
and concurrency, even when an unbounded number of protocol sessions can run.
For example, we can prove the correctness of an authentication protocol for a
secure-channel abstraction and use this result to verify a database server.

To encompass protocols of interest, such logics need to support several
cryptographic operations. Prior work has shown how to model Diffie--Hellman
exponentiation~\cite{BhargavanBDHKSW21,AmorimAG26}, a cornerstone of modern
protocols, but many other operations are still unsupported.  In particular, no
protocol logic currently supports multiplication and inverses in the
Diffie--Hellman group or field operations on group exponents.  Such operations
are crucial to model several protocols.  For example, the HMQV key-exchange
protocol~\cite{Krawczyk05} uses field operations on exponents and
Diffie--Hellman multiplication, whereas the OPAQUE authentication
protocol~\cite{JareckiKX18} relies on multiplicative inverses to compute an
\emph{oblivious pseudo-random function} of the user's password without
transmitting this password to the server.

These advanced operations are tricky to model formally because they validate
several complex equations, such as cancellation of inverses and distributivity
of exponentiation over addition.  These equations mean that attackers have more
possibilities for constructing terms that protocols are trying to protect, such
as a session key, which in turn requires more sophisticated arguments to rule
out an attack.  State-of-the-art automated analyzers offer partial support for
these extended Diffie--Hellman
operations~\cite{SchmidtMCB12,GiampietroSB26,LiskovGRRT19}, but can face
scalability issues when running on some designs.  In this work, we explore a
different corner of the design space, aiming to show how the use of a protocol
logic can help us formalize security arguments for protocols that use such
complex operations.

\subsubsection*{Contributions}
We \emph{extend the term algebra} of Cryptis with exponent field operations and
Diffie--Hellman group operations (\Cref{sec:operations}).  We use a
normalization function based on a library of free algebraic structures to ensure
that the operations satisfy their desired equations.  In \Cref{sec:public}, we
develop a sufficient set of proof rules that guarantees that terms that use
these extended operations can be safely sent over the network. We use our
extensions to develop the first machine-checked proofs of symbolic security for
two authenticated key-exchange protocols: HMQV~\cite{Krawczyk05}
(\Cref{sec:hmqv}) and OPAQUE~\cite{JareckiKX18} (\Cref{sec:opaque}).  The proof
of OPAQUE, in particular, includes a novel formulation of resistance to
offline guessing as a game, which can be stated in a unary logic that does not
support equivalence properties.  Our case studies demonstrate that we can develop modular
proofs of protocol security that can reason about these operations in the
presence of challenging features, such as mutable state and an unbounded number
of sessions.  \Cref{sec:implementation} describes our
implementation. \Cref{sec:related-work} discusses related work.

\subsubsection*{Data Availability}
\ifanonymous
\else
  All of our proofs are machine checked in Rocq and have been merged into the
  Cryptis code base~\cite{CryptisCommit}.
\fi

\section{Background}
\label{sec:background}

This section covers relevant background for our work: the Cryptis symbolic
verification framework and several cryptographic protocols that rely on group
operations.

\subsection{Cryptis}
\label{sec:cryptis-bg}

Cryptis~\cite{AmorimAG26} is a framework for verifying cryptographic systems.
It is implemented as an extension of the Iris separation
logic~\cite{JungKJBBD18} framework in the Rocq (formerly Coq) proof
assistant~\cite{Rocq}, and is based on the Dolev--Yao \emph{symbolic model of
  cryptography}~\cite{DolevY83}.  Agents interact over a network controlled by
an attacker, who is capable of manipulating messages using operations in an
abstract \emph{term algebra}.  Unlike the \emph{computational model}, where
messages are bit strings and programs are probabilistic, the symbolic model does
not encompass adversaries who use randomness or manipulate messages at the bit
level, but it simplifies formal analysis while remaining expressive enough to
rule out many protocol design flaws.

\subsubsection{Workflow}

Cryptis adopts the following verification workflow. Users first model the
protocol in the Cryptis programming language, an expressive higher-order
language with message passing, mutable state and general recursion.  Then, the
users state the intended security properties for the protocol and verify that
the specifications are met using the Cryptis program logic, by writing proof
scripts. Proofs are checked by Rocq to rule out logical errors; any accepted
proof is guaranteed to be sound.

Cryptis supports two styles of specification: \emph{logical} and
\emph{game-based}.  A logical specification uses the specialized connectives of
the Cryptis logic to state that the protocol's security goals are valid after
completion.  A game-based specification is a code snippet where agents interact
in the presence of an attacker that attempts to break the protocol's security;
for example, by guessing the session key exchanged by the two parties.  The game
is secure if no \emph{symbolic} attacker is able to break security (attacks that
exploit randomness or bit-level manipulation are out of scope).

The two styles of specification are complementary.  Logical specifications are
more abstract, and thus harder to trust, but are easier to reuse in larger
proofs---in particular, proofs of correctness for larger systems that rely on
protocols as black boxes.  Game-based specifications are easier to audit,
because they only refer to the operational semantics of the Cryptis programming
language, but they are not meant to be reused.  Users typically start out by
proving a logical specification and then use this logical specification to prove
the security of the corresponding games using the \emph{adequacy} theorem of the
Cryptis logic, which allows transferring program-logic specifications to
properties of the operational semantics of programs.

\subsubsection{Terms}

The term algebra of Cryptis includes integers, pairs, nonces, keys, encryption,
decryption, signatures, signature verification, hashes and Diffie--Hellman
exponentials.  Exponentials are modeled using a single operation of variable
arity, written $t^{\vec{s}}$, which combines a base $t$ with a \emph{list} of
exponents $\vec{s} = [s_1; \ldots; s_n]$ representing the product
$s_1 \cdots s_n$.  We abbreviate $g^{[s]}$ as $g^s$ when no ambiguity can
arise.  Exponentiation satisfies the following equations, written as inference
rules:
\begin{mathpar}
  \inferrule{ }{t^{[]} = t}
  \and
  \inferrule{ }{(t^{\vec{s}_1})^{\vec{s}_2} = t^{\vec{s}_1 \app \vec{s}_2}}
  \and
  \inferrule
  { \vec{s}_1 \equiv_p \vec{s}_2 }
  { t^{\vec{s}_1} = t^{\vec{s}_2} }
\end{mathpar}
where $\vec{s}_1 \app \vec{s}_2$ denotes list concatenation and
$\vec{s}_1 \equiv_p \vec{s}_2$ means that $\vec{s}_1$ is a permutation of
$\vec{s}_2$.  In particular, this guarantees that the two keys computed in
Diffie--Hellman key exchange, $(g^a)^b$ and $(g^b)^a$, are equal to $g^{[a;b]}$.

The above operations are part of the Cryptis programming interface, which is
available to protocol implementations and attackers.  Cryptis also provides
other operations that are merely specification devices and not part of the
programming interface. In particular, there are two \emph{destructors}, $\base$
and $\exps$, to analyze Diffie--Hellman terms.  The $\base$ destructor extracts
the base of an exponential term, whereas $\exps$ extracts its list of exponents,
sorted using a fixed but arbitrary total order on terms.  If a term $t$ is
\emph{not} a Diffie--Hellman exponential (e.g., if it is encrypted), we have
$\base(t) = t$ and $\exps(t) = []$.  We also have
$\base(t^{\vec{s}}) = \base(t)$ and
$\exps(t^{\vec{s}}) \equiv_p \exps(t) \app \vec{s}$. Note that protocols can add
exponents to a term, but cannot remove them, because Cryptis does not include a
term operation for doing so in its interface.

\subsubsection{Normalization}

To validate these equations, Cryptis defines terms as normalized
\emph{pre-terms}, which are freely generated by all operations.  Each operation
is implemented by a \emph{smart constructor} that rewrites its result into
normal form; for exponentials, it maps $t$ and $\vec{s}$ to
$(\base{t})^{\sort(\exps{t} \app \vec{s})}$.

\subsubsection{Public Terms}
In Cryptis, every term $t$ that goes through the network must satisfy a special
predicate $\public{t}$. Intuitively, this predicate states that $t$ can be
safely manipulated by adversaries without compromising the system's security
goal.  Conversely, if $\public{t}$ does \emph{not} hold, adversaries cannot
access $t$, guaranteeing that the term is known only to honest
parties. Key-exchange protocols in Cryptis are proved secure by showing that the
exchanged keys are not public.

The definition of $\PUBLIC$ can be presented by a series of inference rules. For
instance, a pair is public exactly when both of its components are.  Hash terms
are public if and only if they can be shown to be so by these two rules:
\begin{mathpar}
  \inferrule[Pub-Hash]
  { \public{t} }
  { \public{H(t)} }
  \and
  \inferrule[Pub-HashPred]
  { \hashPred~N~\varphi \\
    \later \always \varphi~t }
  { \public{H(N, t)} }
\end{mathpar}
The first rule models the capabilities of the attacker: if the attacker knows
$t$, they can compute $H(t)$ as well.  The second rule allows honest agents to
release the hash of a term that is not necessarily public, provided that a
special \emph{hash predicate} $\varphi$ holds.  In this rule, the assumption
$\hashPred~N~\varphi$ states that $\varphi$ is permanently associated with
hashed terms that are tagged with the tag $N$.  Cryptis uses tagging to enable
compositional verification: if we verify several protocols that use hashing,
each one with its own hash predicates, they can safely run together provided
that they use disjoint tags.  Hash predicates must be chosen by the person
verifying the protocol at the beginning of a proof but are not subject to any
other restrictions: any Cryptis predicate can be a hash predicate.  Note that
$\varphi~t$ is guarded by two modalities. The later modality $\later$ is
required by the Iris logic underlying Cryptis to prevent paradoxical recursive
definitions.  It can be ignored by casual readers. The persistence modality
$\always$ states that the assumption holds without owning any ephemeral
separation-logic resources.  This restriction is required to make the $\PUBLIC$
predicate persistent, which guarantees that attackers can duplicate public terms
at will.  In addition to hash predicates, Cryptis also features encryption
and signature predicates.  Since they are used like hash predicates, we
omit their rules.

For an exponential, the following two rules apply:
\begin{mathpar}
  \inferrule[Pub-Exp]
  { \public{t} \\ \public{s} }
  { \public{t^s} }
  \and
  \inferrule[Pub-ExpPred]
  { \exps(t) \neq [] \\
    \forall s \in \exps(t), \expPred{s}{t} }
  { \public{t} }
\end{mathpar}

Rule \textsc{Pub-Exp} models the capabilities of the attacker, just like
\textsc{Pub-Hash}.  Since $(t^{\vec{s}_1})^{s_2} = t^{\vec{s}_1 \app [s_2]}$,
this rule lets the attacker extend the exponent list of any public exponential.
Rule \textsc{Pub-ExpPred} allows a protocol to declare an exponential public
even when some of its exponents are secret, provided that every exponent $s$ is
covered by the predicate $\expPred{s}{T}$ for the exponential $T$ in question.
This predicate, which we discuss in more detail below, intuitively describes
which terms $T$ the nonce $s$ allows to be public.

These two rules are the \emph{only} ways of showing that an exponential is
public: if $\exps(t) \neq []$, then
\[
  \begin{array}{rcl}
    \public{t} & \iff & (\exists r_0 \vec{r}, \exps(t) \equiv_p r_0 :: \vec{r} \\
    & & \qquad {} \land \public{\base(t)^{\vec{r}}} \land \public{r_0}) \\
    & & {} \lor (\forall s \in \exps(t), \expPred{s}{t}).
  \end{array}
\]
The first case says that the term was shown public with \textsc{Pub-Exp},
whereas the second case says the \textsc{Pub-ExpPred} rule was used instead.  As
we will see, this inversion principle allows us to prove that a term is
\emph{not} public by ruling out both disjuncts.

\subsubsection{Nonces and Exponent Predicates}
The predicate $\expPred{s}{T}$ lets each protocol decide, on a per-secret basis,
in which exponentials a secret exponent may appear publicly.\footnote{%
  In the original artifact, this predicate is called $\dhPred$; we use the name
  adopted by the current version of Cryptis.}  Only nonces can play this role:
if $s$ is not a nonce, then $\expPred{s}{T}$ is simply false.  When a Cryptis
program generates a nonce $a$, the user picks two predicates on terms, $P$ and
$Q$, and the specification of nonce generation yields
\[
  \begin{array}{l}
    \{ \top \}\; \cf{mk\_nonce}\;() \\
    \{ a, \;
       \left(\Sep_{t \in T(a)} \termToken{t}{\top}\right) \\
    \phantom{\{ a, \;} {} \ast
       \always (\public{a} \iff \later \always P\;a) \\
    \phantom{\{ a, \;} {} \ast
       \always (\forall t, \expPred{a}{t} \iff \later \always Q\;t) \}.
  \end{array}
\]
Thus, $P$ governs under which conditions the nonce itself may become public,
whereas $Q$ governs in which exponentials $t$ the nonce may appear as an
exponent.  The postcondition also mentions \emph{tokens} associated with any
term $t$ in some set $T(a)$ of terms derived from $a$.  These tokens allow us to
permanently associate \emph{ghost state} with such terms, which allows programs
to coordinate on their usage.  For example, if two agents exchange a session key
derived from nonces, they can attach ghost state to these nonces to record how
many messages have been encrypted under that session key.

\subsubsection{Diffie--Hellman Key Exchange}
To see how these rules work together, consider two parties that generate
Diffie--Hellman secrets $a$ and $b$.  The original Cryptis paper states that
$\public{g^{[a;b]}} \iff \public{a} \lor \public{b}$,
which intuitively says that the Diffie--Hellman key $g^{ab}$ is known to the
attacker exactly when one of the secrets $a$ or $b$ is.  In reality, however,
the formal Cryptis development \emph{derives} this equivalence from the rules we
showed above.  When allocating a Diffie--Hellman nonce $n$, we pick the exponent
predicate $\expPred{n}{t}$ defined as $\later \always ({|{\exps{t}}|} = 1)$.  On
the one hand, this means that the key shares $g^a$ and $g^b$ are public, thanks
to the \textsc{Pub-ExpPred} rule, which allows them to be sent in the clear to
the other party.  On the other hand, consider the shared secret $g^{[a;b]}$.  If
it were public, the inversion principle would imply that one of the previous two
rules was used to derive it.  Rule \textsc{Pub-ExpPred} could not have been
used, since the shared secret has two exponents, which is not allowed by the
chosen exponent predicate.\footnote{%
  We are glossing over one minor technical point, which is that we only get a
  contradiction under the later modality $\later$, which requires a slight yet
  harmless adjustment to the right-hand side of the equivalence.  } %
The only possibility is that \textsc{Pub-Exp} was used to show that $g^{[a;b]}$
is public, which implies that one of its exponents must also be public.

\subsection{HMQV}
\label{sec:hmqv-bg}

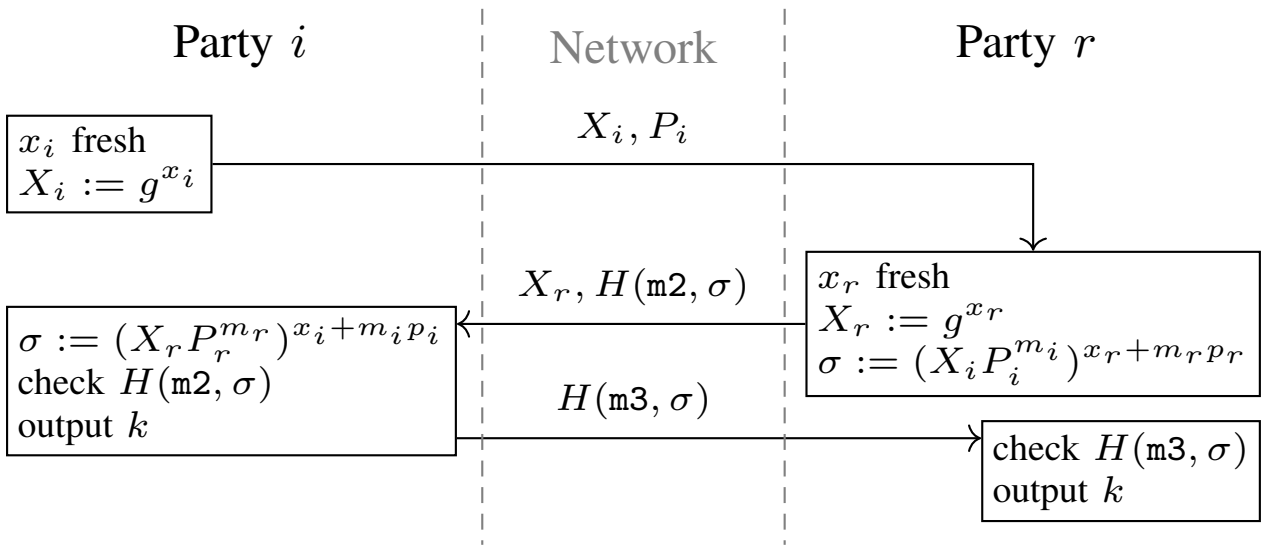
\begin{figure}[t]
  \centering
  \tikzset{
    party/.style={font=\small},
    comp/.style={draw, font=\scriptsize, align=left, inner sep=2pt},
    msg/.style={above, font=\scriptsize},
    lane/.style={densely dashed, gray},
  }
  \begin{tikzpicture}
    \def\lsep{3.2}
    \def\rsep{5.2}
    \coordinate (net) at ({(\lsep+\rsep)/2},0);
    \node[party] at ({\lsep/2},0) {Party $i$};
    \node[party, gray] at (net) {Network};
    \node[party] at ({(\rsep+8.4)/2},0) {Party $r$};
    \node[comp, anchor=north west] (i1) at (0.05,-0.45) {
      $x_i$ fresh \\
      $X_i := g^{x_i}$
    };
    \node[comp, anchor=north east] (j1) at (8.35,-1.35) {
      $x_r$ fresh \\
      $X_r := g^{x_r}$ \\
      $\sigma := (X_i P_i^{m_i})^{x_r + m_r p_r}$
    };
    \def\corner{0.12}
    \path (j1.west) ++(0,\corner) coordinate (i2top);
    \node[comp, anchor=north west] (i2) at (i1.west |- i2top) {
      $\sigma := (X_r P_r^{m_r})^{x_i + m_i p_i}$ \\
      check $H(\tf{m2},\sigma)$ \\
      output $k$
    };
    \path (i2.south east) ++(0,\corner) coordinate (i2out);
    \path (i2out) ++(0,\corner) coordinate (j2top);
    \node[comp, anchor=north east] (j2) at (8.35,0 |- j2top) {
      check $H(\tf{m3},\sigma)$ \\
      output $k$
    };

    \draw[->] (i1.east) -| (j1.north);
    \node[msg] at (i1.east -| net) {$X_i, P_i$};
    \draw[->] (j1.west) -- (j1.west -| i2.east);
    \node[msg] at (j1.west -| net) {$X_r, H(\tf{m2},\sigma)$};
    \draw[->] (i2out) -- (i2out -| j2.west);
    \node[msg] at (i2out -| net) {$H(\tf{m3},\sigma)$};

    \path (j2.south) ++(0,-0.15) coordinate (bot);
    \draw[lane] (\lsep,0.25) -- (\lsep,0 |- bot);
    \draw[lane] (\rsep,0.25) -- (\rsep,0 |- bot);
  \end{tikzpicture}
  \caption{HMQV-C protocol flow, where $i$ is the initiator and $r$ the
    responder.  The multipliers are $m_i = H(\tf{init}, X_i, P_r)$ and
    $m_r = H(\tf{resp}, X_r, P_i)$, and the session key is
    $k = \deriveKey{(H(\tf{key},\sigma))}$.}
  \label{fig:hmqv}
\end{figure}

The HMQV protocol~\cite{Krawczyk05} is a variant of Diffie--Hellman key exchange
that achieves authentication with cheap cryptographic primitives, without the
need for digital signatures.  We consider the HMQV-C variant, which includes an
explicit key confirmation step (cf.~\Cref{fig:hmqv}). Each party $a$ keeps a
long-term private key $p_a$ and a derived public key $P_a = g^{p_a}$.  To
exchange a session key with a responder $r$, an initiator $i$ proceeds as
follows: it generates a fresh \emph{ephemeral} private key $x_i$ and sends the
ephemeral public key $X_i = g^{x_i}$ to $r$, together with $P_i$.  The responder
does the same with its own ephemeral key $x_r$.  Each party can then compute the
HMQV element
\[
  \sigma = Y_r^{x_i + m_i p_i}
         = Y_i^{x_r + m_r p_r},
\]
where $Y_a = X_aP_a^{m_a}$ and the multipliers are
$m_i = H(\tf{init}, X_i, P_r)$ and $m_r = H(\tf{resp}, X_r, P_i)$. The hashes
$H(\tf{m2},\sigma)$ and $H(\tf{m3},\sigma)$ guarantee that the connection is
authentic, because they can only be computed by the protocol participants with
their long-term and ephemeral private keys.

\subsection{OPRF}
\label{sec:oprf}

An \emph{oblivious pseudorandom function} (OPRF) scheme is a protocol that
allows two parties $i$ and $j$ to jointly compute a value $y = F_k(x)$, where
$x$ and $k$ are secrets known only to $i$ and $j$ and $F$ is a pseudorandom
function keyed by $k$.  The protocol guarantees that $i$ learns the output $y$
without revealing anything about $x$ or $y$ to $j$, but also without learning
anything about the key $k$.  One way of achieving this is to use a hash function
$H$ and execute the following protocol: $i$ samples a random $r$ and sends
$\alpha \triangleq H(x)^r$ over to $j$.  Upon receipt, $j$ computes
$\beta \triangleq \alpha^k$ and sends it to $i$. Finally, $i$ computes
$y = H(x,\beta^{\frac{1}{r}})$.  During a normal run of the protocol, we thus
have $y = H(x,H(x)^k)$ due to the cancellation of exponents, which behaves as a
pseudorandom function of $x$ keyed by $k$.

\subsection{OPAQUE}
\label{sec:opaque-bg}

OPAQUE~\cite{JareckiKX18}, now specified in RFC~9807~\cite{RFC9807}, is a
password-authenticated key-exchange (PAKE) protocol. Like other PAKE protocols, OPAQUE is designed to withstand a variety
of \emph{offline} guessing attacks, where an attacker attempts to learn user
passwords by sourcing a dictionary of common passwords and auxiliary information
derived from the users' true passwords, such as transcripts of past handshakes.
Because passwords have low entropy, PAKE protocols do not attempt to prevent
\emph{online} guessing attacks, where the attacker attempts to learn a password
by impersonating either the server or the client during a handshake.  Though
dangerous, such attacks can be mitigated by orthogonal
measures~\cite{JareckiKX18}, although these measures are less effective when
the attacker impersonates the server, because the burden of detecting the
attack then falls on the clients~\cite{ChristianGAZ26}.

OPAQUE builds on an authenticated key exchange such as HMQV, with one
difference: the user does not keep any long-term keys.  Instead, the server
generates them during a \emph{registration} phase, in which it receives the user
identifier $uid$ and the password $pw$ over a secure channel.  The server
generates a key $k_s$ for an OPRF $F$ and two long-term key pairs, $(p_s, P_s)$
for itself and $(p_u, P_u)$ for the user, and stores the password file
\[
  \vf{file}[uid] = (k_s, p_s, P_s, P_u, \vf{env}),
\]
where the \emph{envelope} $\vf{env} = \cf{AuthEnc}_{rw}(p_u, P_u, P_s)$ encrypts
the user's keys under the key $rw = F_{k_s}(pw)$.  As in other PAKE protocols,
the server stores no other representation of the password or of the user's
private key.

\begin{figure}[t]
  \centering
  \tikzset{
    party/.style={font=\small},
    comp/.style={draw, font=\scriptsize, align=left, inner sep=2pt},
    msg/.style={above, font=\scriptsize},
    lane/.style={densely dashed, gray},
  }
  \begin{tikzpicture}
    \def\lsep{3.2}
    \def\rsep{5.2}
    \coordinate (net) at ({(\lsep+\rsep)/2},0);
    \node[party] at ({\lsep/2},0) {Client $u$};
    \node[party, gray] at (net) {Network};
    \node[party] at ({(\rsep+8.4)/2},0) {Server $s$};
    \node[comp, anchor=north west] (u1) at (0.05,-0.45) {
      $r, x_u$ fresh \\
      $\alpha := H(pw)^r$ \\
      $X_u := g^{x_u}$
    };
    \node[comp, anchor=north east] (s1) at (8.35,-1.6) {
      $(k_s, p_s, P_s, P_u, \vf{env})$ \\
      \quad ${} := \vf{file}[uid]$ \\
      $x_s$ fresh \\
      $X_s := g^{x_s}$ \\
      $\beta := \alpha^{k_s}$ \\
      $A_s := H(\tf{A_s}, K, ssid')$
    };
    \def\corner{0.12}
    \path (s1.west) ++(0,\corner) coordinate (u2top);
    \node[comp, anchor=north west] (u2) at (u1.west |- u2top) {
      $rw := H(pw, \beta^{r^{-1}})$ \\
      $(p_u, P_u, P_s)$ \\
      \quad ${} := \cf{AuthDec}_{rw}(\vf{env})$ \\
      check $A_s$ \\
      $A_u := H(\tf{A_u}, K, ssid')$ \\
      output $SK$
    };
    \path (u2.south east) ++(0,\corner) coordinate (u2out);
    \path (u2out) ++(0,\corner) coordinate (s2top);
    \node[comp, anchor=north east] (s2) at (8.35,0 |- s2top) {
      check $A_u$ \\
      output $SK$
    };

    \draw[->] (u1.east) -| (s1.north);
    \node[msg] at (u1.east -| net) {$uid, \alpha, X_u$};
    \draw[->] (s1.west) -- (s1.west -| u2.east);
    \node[msg, align=center] at (s1.west -| net)
      {$\beta, X_s,$ \\ $\vf{env}, A_s$};
    \draw[->] (u2out) -- (u2out -| s2.west);
    \node[msg] at (u2out -| net) {$A_u$};

    \path (s2.south) ++(0,-0.15) coordinate (bot);
    \draw[lane] (\lsep,0.25) -- (\lsep,0 |- bot);
    \draw[lane] (\rsep,0.25) -- (\rsep,0 |- bot);
  \end{tikzpicture}
  \caption{Authentication phase of OPAQUE.  Each party computes the HMQV
    element $\sigma$ as in \Cref{fig:hmqv}, with $u$ as the initiator and
    $s$ as the responder, and $K = H(\tf{K}, \sigma)$,
    $ssid' = H(\tf{ssid'}, uid, \alpha)$ and
    $SK = H(\tf{SK}, K, ssid')$.}
  \label{fig:opaque}
\end{figure}
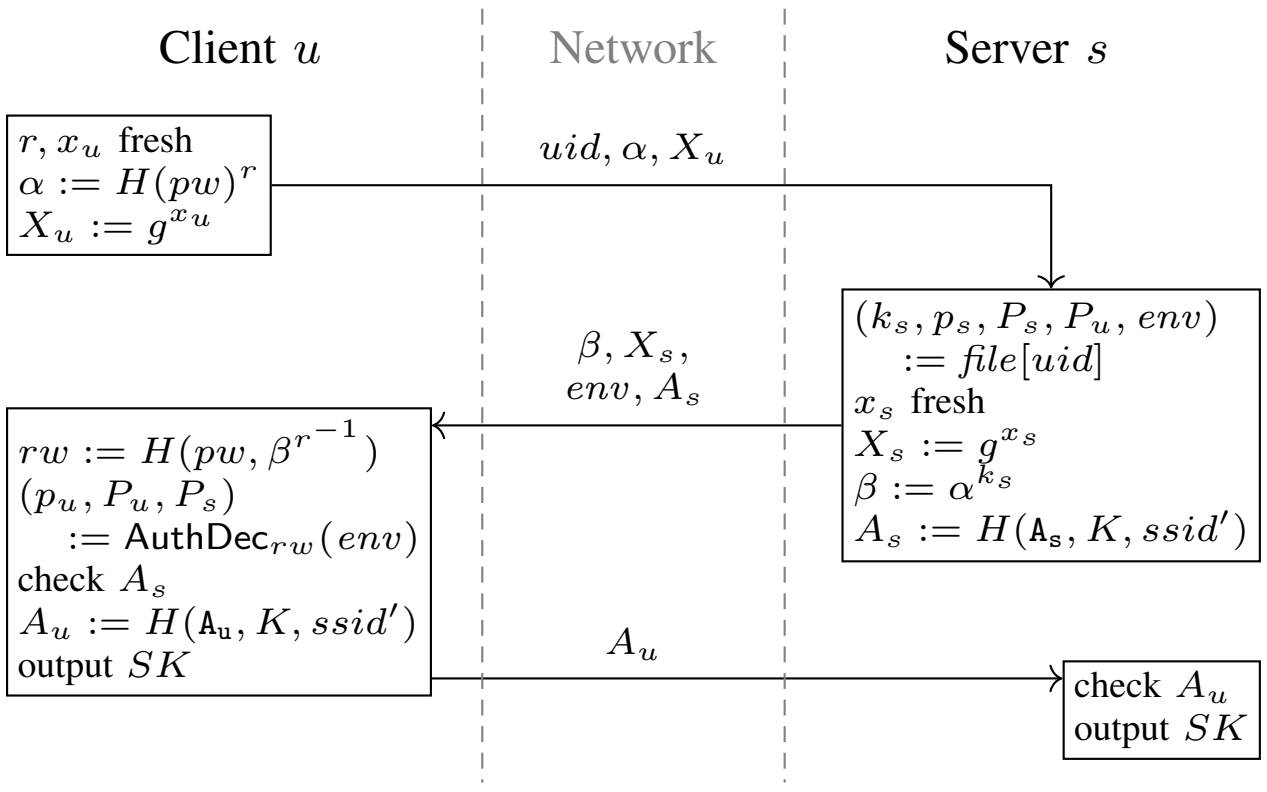

\Cref{fig:opaque} shows the authentication phase, which roughly interleaves the
messages of HMQV-C (\Cref{fig:hmqv}) with those of the OPRF protocol of
\Cref{sec:oprf}, where the client $u$ acts as the initiator and the server $s$
as the responder.  The client includes its identifier $uid$ in the first
message, so that the server can look up its password file.  When the client
receives the envelope from the server, it decrypts its long-term keys using the
OPRF result $rw = F_{k_s}(pw)$.  Because $rw$ is computed with an OPRF, the
password $pw$ and the key $k_s$ are protected from eavesdroppers and the server
never gets to see $pw$, which protects the password against server-side
programming errors or accidental logging.  Finally, instead of hashing the HMQV
element $\sigma$ directly, the parties derive the authenticators $A_s$ and $A_u$
and the session key $SK$ from $K = H(\tf{K}, \sigma)$ and a session identifier
$ssid'$ that binds $\alpha$.

One feature of OPAQUE sets it apart from prior PAKEs: its resistance to
\emph{pre-computation attacks}. Because PAKE servers usually do not store a
password in plaintext, leaking the password file does not directly reveal
passwords to an attacker. However, the password may still be revealed
\emph{indirectly}.  If the password's representation can be computed by the
attacker (e.g., hashing the password combined with a public salt), then the
attacker can pre-compute a set of candidate representations based on a
dictionary of common passwords.  If the password file leaks, the attacker can
use this database of pre-computed representations to find out instantaneously
which user accounts use passwords in the dictionary.  OPAQUE prevents this
attack by keeping the OPRF key $k_s$ hidden in the password file.  If the file
leaks, attackers can use the key to compute the candidate representations, but
the computation cannot begin \emph{before} the leak.

\section{Extending the Term Algebra}
\label{sec:operations}

\begin{figure*}
  \begin{minipage}[t]{0.5\linewidth}%
    \centering
    Field of exponents
    \begin{align*}
      a + b &= b + a & a b &= b a \\
      (a + b) + c &= a + (b + c) & (a b) c &= a (b c) \\
      0 + a &= a & 1_{\X} a &= a \\
      a + (-a) &= 0 & a a^{-1} &= 1_{\X} \quad (a \neq 0) \\
      (a + b) c &= a c + b c & 0^{-1} &= 0
    \end{align*}
  \end{minipage}%
  \begin{minipage}[t]{0.5\linewidth}%
    \centering
    Diffie--Hellman group and exponentiation
    \begin{align*}
      u \cdot v &= v \cdot u & (g^a)^b &= g^{a b} \\
      (u \cdot v) \cdot w &= u \cdot (v \cdot w) & g^a \cdot g^b &= g^{a + b} \\
      1_{\DH} \cdot u &= u & g^{1_{\X}} &= g \\
      u \cdot u^{-1} &= 1_{\DH} & (u \cdot v)^a &= u^a \cdot v^a
    \end{align*}
  \end{minipage}%
  \caption{Equational laws for new Cryptis operations, where $a$, $b$ and $c$
    are exponents and $g$, $u$, $v$ and $w$ are elements of the Diffie--Hellman
    group.  The two multiplicative units, $1_{\X}$ and $1_{\DH}$, are different.
    We drop the subscripts or reuse notation when no confusion can arise
    (e.g., $a^{-1}$ might denote the multiplicative inverse in the field of
    exponents or the inverse in the Diffie--Hellman group).  Following a common
    convention, the inverse of $0$ is $0$.}
  \label{fig:algebraic-laws}
\end{figure*}

To support protocols like the ones of \Cref{sec:background}, we have extended
Cryptis with Diffie--Hellman group operations and field operations for their
exponents.  More explicitly, the Diffie--Hellman group allows us to multiply and
invert elements, whereas exponents can be added, subtracted, multiplied, and
inverted (provided that they are nonzero).  These operations satisfy standard
equational laws (cf.~\Cref{fig:algebraic-laws}) and interact as expected with
the Diffie--Hellman exponentiation operation that was already present in Cryptis.
For simplicity, we have chosen to merge these operations into a single sort of
cryptographic terms, but we foresee no major difficulty in splitting them into
separate sorts (e.g., for plaintexts, exponents, and the Diffie--Hellman group).
Because exponent multiplication became a first-class operation, we replaced the
old exponentiation constructor on pre-terms, which took a base and a list of
exponents, with a single operation that takes two terms.

The Diffie--Hellman operations represent a prime-order group.
Our symbolic model does not rely on any computational assumption, but it is
meant to abstract groups in which Diffie--Hellman problems are hard, as required
by the computational security proofs of HMQV and OPAQUE.  The exponent
operations represent arithmetic modulo the order of that group.  Because the
order is prime, any nonzero element can be inverted.

Validating the desired equations for these new operations required an overhaul
of the normalization infrastructure that was present in Cryptis.  The challenge
is that there are several interactions between the new operations, so it was not
straightforward to normalize an expression one smart constructor at a time.  We
solved this by defining a hierarchy of free algebraic constructions, such as
free Abelian groups, free rings, rational fractions and free vector spaces. Each
construction describes the most general way of extending a carrier type with
operations of the structure while validating its equations.  Then, we defined
two quotienting functions on pre-terms: one that quotients only the topmost
exponent operations, by interpreting a pre-term as a rational fraction with
variables labeled by pre-terms, and another one that quotients only the topmost
Diffie--Hellman operations, by interpreting a pre-term as a rational combination
of terms scaled by such rational fractions, where DH multiplication corresponds
to vector addition and DH exponentiation corresponds to vector scaling.  To
normalize a pre-term, each smart constructor applies these quotienting functions
and maps the resulting structures back to pre-terms, which has the effect of
rearranging the operations into a canonical form.  Rather than importing these
data structures from existing libraries, such as std++~\cite{stdpp} and
MathComp~\cite{MahboubiT20}, we have opted to synthesize them from scratch using
a coding agent.  This allowed us to use an implementation that could easily be
translated into HeapLang, the object language underlying Cryptis and Iris.  We
were also able to prove that the laws of \Cref{fig:algebraic-laws} are complete:
two pre-terms denote the same term if and only if they are related by the least
congruence that contains these laws, so terms are exactly pre-terms modulo the
equational theory of the figure.  Besides normalization, the implementation of
these algebraic theories was also useful to reason about protocols that use the
new operations (cf.~\Cref{sec:hmqv}).

The addition of inverses required several adjustments to supporting lemmas in
Cryptis. For example, the size of $t^s$ is no longer necessarily larger than the size of
$t$, because $s$ may cancel one of the exponents of $t$, and $u^{(-)}$ is only
injective when $u \neq 1$, because $1^s = 1$.

We say that a term is an \emph{exponent atom} or a \emph{Diffie--Hellman atom}
if it can be written so that its topmost operation is not an exponent field
operation or a Diffie--Hellman operation.  Each term $t$ can be written uniquely
as a rational fraction of exponent atoms or as a Diffie--Hellman product of the
form $\prod_{g \in \bases(t)} g^{c_g}$, where $\bases(t)$ is a finite set of
Diffie--Hellman atoms and the coefficients $c_g$ are nonzero.  If
$g \in \bases{t}$, we define $\log_g t$ to be the coefficient $c_g$; otherwise,
we set $\log_g t = 0$.  This definition validates many of the usual laws of
logarithms, such as $\log_g t_1t_2 = \log_g t_1 + \log_g t_2$ and
$\log_g t^a = a \log_g t$.  If $\log_g t_1 = \log_g t_2$ for every $g$, then
$t_1 = t_2$.  Moreover, if both $g$ and $g'$ are Diffie--Hellman atoms, then
$\log_g g' = \bone_{g = g'}$.

\section{Public Terms}
\label{sec:public}

After defining the new operations, we must extend the $\PUBLIC$ predicate to
describe when terms can be safely sent over the network.  Because $\PUBLIC$
describes which terms can be manipulated by the attacker, it must be preserved
by these operations; that is, if $o$ is an operation of $n$ arguments, we must
be able to prove
$\bigwedge_{i=1}^n \public{t_i} \Rightarrow \public{o(t_1,\ldots,t_n)}$.  This
intuitively means that the attacker is capable of applying $o$ to the terms it
knows.

The definition of $\public{t}$ proceeds by recursion on the size of $t$.  If $t$
is an atomic exponent or an atomic Diffie--Hellman term, the definition follows
the original one used by Cryptis.  If $t$ is a non-atomic exponent, then
$\public{t} \triangleq \bigwedge_{v \in \vars(t)} \public{v}$, where $\vars(t)$
is the set of variables that appear in the rational-fraction representation of
$t$.  This definition is well-formed because all variables $v$ are strictly
smaller than $t$.  It also guarantees that $\PUBLIC$ is closed under all
exponent field operations, because
$\vars(o(\vec{t})) \subseteq \bigcup_{t \in \vec{t}} \vars(t)$.

\subsection{Exponentials}
\label{sec:public:exponentials}
Adapting the rules for exponentials was more delicate.  One issue is that the
definition of $\PUBLIC$ originally proceeded by recursion on the size of the
term, which is no longer compatible with the \textsc{Pub-Exp} rule. The rule
says that we can prove $\public{t^s}$ by checking recursively if $\public{t}$
and $\public{s}$ hold, but the recursive call might not be valid because $t^s$
could be larger than $t$, due to the possibility of cancellation.  We could remove
the rule, but we would need to replace it with something else, since this property is
needed to model the attacker's capabilities.

\begin{definition}[Public Exponentials]
  \label{def:public:exp}
  Suppose that $g$ is a Diffie--Hellman atom and that $m \neq 1$ is a monomial
  over exponent atoms.  We write $x \in m$ when $x$ occurs in $m$, and $m/x$ for
  the monomial obtained by removing one occurrence of $x$ from $m$.  We say that
  $\public{g^m}$ holds if and only if it can be derived by one of the rules of
  \Cref{fig:public-dh} and $g^m$ satisfies the \emph{release condition}
  \[
    \forall x \in m,\ \always (\public{x} \Rightarrow \public{g^{m/x}}).
  \]  We lift this definition to arbitrary
  non-atomic Diffie--Hellman terms: if
  $t = \prod_{g \in \bases(t)} g^{\frac{\sum_i m_{g,i}}{d_g}}$ is non-atomic,
  where each $m_{g,i}$ is a monomial over exponent atoms and each $d_g$ is a
  polynomial over exponent atoms, we define
  $\public{t} = \bigwedge_{g \in \bases(t)}\bigwedge_i \public{g^{m_{g,i}}}$.
\end{definition}

\begin{figure}[t]
  \begin{mathpar}
    \inferrule[Pub-Exp-Add-Pub]
    { x \in m \\
      \public{x} \\
      \public{g^{m/x}} }
    { \public{g^m} }
    \and
    \inferrule[Pub-Exp-Add-ExpPred]
    { x \in m \\
      \expPred{x}{g^m} \\
      \public{g^{m/x}} }
    { \public{g^m} }
    \and
    \inferrule[Pub-ExpPred*]
    { m \neq 1 \\
      \forall x \in m,\ \expPred{x}{g^m} }
    { \public{g^m} }
  \end{mathpar}
  \caption{Rules for deriving $\PUBLIC$ for an exponential $g^m$, where $g$ is
    a Diffie--Hellman atom and $m$ is a monomial over exponent atoms.  Each rule
    applies only if $g^m$ also satisfies the release condition of
    \Cref{def:public:exp}.}
  \label{fig:public-dh}
\end{figure}

In words, the release condition says that, if $g^m$ is public, then any exponent
$x$ in $m$ can be removed once it becomes public.  The rules describe how $g^m$
can become public.  The rules \textsc{Pub-Exp-Add-Pub} and
\textsc{Pub-Exp-Add-ExpPred} allow us to add an exponent $x$ to an existing
public exponential $g^{m/x}$.  The first one requires $x$ to be public, and
models the attacker; the second one requires $x$ to allow the result to be made
public.  The last rule, \textsc{Pub-ExpPred*}, is carried over from the original
Cryptis definition. It allows $g^m$ to be made public if all of its exponents
allow it.  This definition is well-founded because we only check $\PUBLIC$ at terms
that are strictly smaller than $g^m$: namely, $g$, the exponents $x \in m$ and
the exponentials $g^{m/x}$.

Together, the release condition and the rules imply that any atomic public exponent can be
either removed or added.  Since a general term is public if and only if its
factors are public, we can prove \textsc{Pub-Exp} as a derived rule.  We can
also prove the following generalization of \textsc{Pub-Exp-Add-ExpPred}:

\begin{lemma}
  \label{lem:public:exp-consent}
  Let $t_1$ be a public term and $t_2$ be an exponent atom.  Suppose that for
  every $b \in \bases(t_1)$ and every monomial $m$ such that $\public{b^m}$,
  $\expPred{t_2}{b^{mt_2}}$ holds.  Then $t_1^{t_2}$ is public.
\end{lemma}

Moreover, we can prove the following \emph{inversion principle}, which will be
useful when reasoning about the confidentiality of terms.

\begin{lemma}[Inversion for Public Exponentials]
  \label{lem:inversion-public-exp}
  Suppose that $m_1$ and $m_2$ are monomials such that $m_2 \neq 1$ and $m_1m_2$
  is a summand of the numerator of $\log_k t$.  If $t$ is public, we can find an
  atom $x \in m_2$ such that either (1) $x$ is public, or (2) we can factor
  $m_1 = m_{11}m_{12}$ with $\expPred{x}{k^{m_{12}m_2}}$.
\end{lemma}

This result is proved by induction on the size of $t$.  Intuitively, it
guarantees that, if we know that an exponential $g^{x_1 \cdots x_n}$ is public,
then either one of the exponents is public or we can find another term $t_2$
that contains the same exponents and that is allowed by one of the $x_i$
($\expPred{x_i}{t_2}$).  If we know how $\PUBLIC$ and $\EXPPRED$ were chosen for
each one of these exponents, we might be able to derive a contradiction.

Finally, when a large Diffie--Hellman term is public, it forces many of its
subterms to be public:

\begin{lemma}
  \label{lem:public-exp-get-monomial}
  Let $t$ be a public term and $g$ be a Diffie--Hellman atom.  If $m$ is a
  monomial with a nonzero coefficient in the numerator of $\log_g t$, then
  $g^m$ is public.
\end{lemma}

\subsection{Porting Existing Case Studies}
\label{sec:public:porting}

Before looking at new protocols, it is important to ensure that our
modifications did not break any existing Cryptis proofs.  Despite the generality
of the $\PUBLIC$ predicate for handling exponential terms, the only use of this
infrastructure was to verify various flavors of Diffie--Hellman key exchange.
The proofs of these protocols did not require any major changes.  Similarly to
\Cref{sec:cryptis-bg}, we generate each DH private key $x$ so that
$\expPred{x}{t}$ holds if and only if $\later t = k^x$ for some Diffie--Hellman
atom $k$.  If $g$ is public, we use \Cref{def:public:exp} to argue that $g^x$ is
public.  Now, suppose that we have two DH private keys $x$ and $y$ with
$\EXPPRED$ defined as above.  We use \Cref{lem:inversion-public-exp} with
$k = g$, $m_1 = 1$, $m_2 = xy$ and $t = g^{xy}$, which satisfy all hypotheses
of the lemma.  Then, we learn that one of $x$ and $y$ must either be public or
allow $g^{xy}$ to be public.  We can rule out the second possibility
because $g^{xy}$ has two exponents, which would contradict the predicates
of $x$ and $y$.  Therefore, at least one of $x$ and $y$ must be public.

\subsection{Limitations}
\label{sec:public:limitations}

As we will see, our revised definition of $\PUBLIC$ is expressive enough to
verify HMQV and OPAQUE. However, it is far from being complete: it fails to
encompass several harmless terms that are sent by real protocols.  Regarding
field expressions, it only allows disclosing an expression when all of its atoms
are already known to the attacker.
This rules out common protocols that
publish exponents masked by fresh nonces.  For example, a Schnorr
signature~\cite{Schnorr91} on a message $M$ under a private key $x$ consists of
a challenge $c = H(g^r, M)$ and a response $s = r + cx$, where $r$ is a fresh
nonce.  The response can be safely disclosed, because $r$ masks $x$, but
neither $r$ nor $x$ is public, so our definition does not allow $s$ to be sent
over the network.
Since these values are exponents rather than group elements, they cannot be
supported by generalizing the rules for Diffie--Hellman terms alone.

Another issue is that $\EXPPRED$ only allows an atom to declare as public terms
of the form $g^m$, all other terms being derived from this base case.  This
seems limiting for applications such as the ElGamal encryption scheme: given a
public key $X = g^x$ and a message $m$, we produce the ciphertext
$(m \cdot X^r, g^r)$, where $r$ is a fresh nonce.  Under our proposed rules,
this ciphertext can only be published if both $m$ and $X^r$ are public, so we
would not be able to encrypt any messages that should actually remain secret.

\section{Case Study: HMQV}
\label{sec:hmqv}

Now that we have all the new operations and reasoning principles in place, let
us look at some case studies.  Our first case study is the HMQV-C protocol of
\Cref{sec:hmqv-bg}, which we implemented in the Cryptis programming language
takes less than a hundred lines of code.

\subsection{Properties of the HMQV Formula}
\label{sec:hmqv-pure}

As a stepping stone to analyzing the protocol, we will establish several
properties of the HMQV key-exchange formula, which do not rely on the $\PUBLIC$
predicate. First, by rearranging exponentiation and multiplication, we can show
that
$\sigma_i(p_i, x_i, g^{p_r}, g^{x_r}) = \sigma_r(p_r, x_r, g^{p_i}, g^{x_i})$,
which says that agents are able to compute the same session key.  Second, the
HMQV secret contains several factors, which will allow us to reason about the
secrecy of the session key.

\begin{lemma}[HMQV Factors]
  \label{lem:hmqv-factors}
  Let $a$ and $b$ denote opposite protocol roles and
  $k = \sigma_a(p_a, x_a, g^{p_b}, X_b)$ be the HMQV formula.  Let $m$ be either
  $p_ap_b$, $x_ap_b$, or $x_ax_b$ (this last case provided that $X_b$ is of the
  form $g^{x_b}$).  The numerator of $\log_g k$ contains a monomial that is a
  multiple of $m$.
\end{lemma}

Finally, the session key itself uniquely determines which keys were used to
compute it, as the following result shows.

\begin{lemma}[HMQV Injectivity]
  \label{lem:hmqv-injectivity}
  Let $a$ and $b$ denote opposite protocol roles. Suppose that we have a key $k$
  such that
  $k = \sigma_a(p_a,x_a,g^{p_b},X_b) = \sigma_b(p_b',x_b',P_a',X_a'),$ where
  $P_a' \neq 1$.  Then, $g^{p_a} = P_a'$, $g^{x_a} = X_a'$, $p_b = p_b'$ and
  $X_b = g^{x_b'}$.  Here, the private keys (e.g., $p_a$ and $x_a$) range over
  nonces, whereas the public keys (e.g., $X_a$) range over arbitrary terms.
\end{lemma}

This result describes a situation where two parties acting as $a$ and $b$ have
computed the same session key from their own private keys and the public keys
they believe to belong to the other party.  The result guarantees that all keys
match, provided that we know that the peer's public key is not 1.

\subsection{Reasoning About Secrecy}
\label{sec:hmqv-secrecy}

\Cref{lem:hmqv-factors} tells us that several monomials $m$ must appear in the
HMQV secret, and $g^m$ must become public if the secret leaks
(\Cref{lem:public-exp-get-monomial}).  More formally, we have the following
result. We say that a term $k$ is a valid HMQV private key if its exponent
predicate is defined as in \Cref{sec:cryptis-bg}, for Diffie--Hellman key
exchange: $\expPred{k}{t}$ if and only if $\later t = b^k$ for some
Diffie--Hellman atom $b$.

\begin{lemma}[HMQV Secrecy]
  \label{lem:hmqv-secrecy}
  Let $a$ and $b$ be opposite protocol roles. If $p_a$, $x_a$ and $p_b$ are
  valid HMQV private keys and $\public{(\sigma_a(p_a,x_a,g^{p_b}, X_b))}$, then
  either $\public{p_a}$ and $\public{x_a}$ hold, or $\public{p_b}$ holds.
  Moreover, if $X_b = g^{x_b}$, where $x_b$ is a valid HMQV private key, we know
  that either $\public{p_a}$ and $\public{x_a}$ hold, or both $\public{p_b}$ and
  $\public{x_b}$ hold.
\end{lemma}

The first conclusion, where the peer's ephemeral key $X_b$ may come from the
attacker, underlies resistance to \emph{key compromise impersonation}: the key
stays secret while $x_a$ and $p_b$ do, even if $p_a$ leaks.  The second one
yields \emph{forward secrecy}: if both ephemeral keys stay secret, as they do
between honest parties that delete them, so does the session key, even if both
long-term keys leak afterwards (cf.~\Cref{sec:hmqv-logical}).

\subsection{Logical Specifications}
\label{sec:hmqv-logical}

The lemmas we have shown allow us to prove logical specifications for the HMQV
functions.  Like similar Cryptis results, such as the verification of the NSL
and ISO-DH protocols~\cite{AmorimAG26}, these specifications guarantee the
\emph{secrecy} of the exchanged session key as well as its \emph{authenticity}.

\begin{figure*}[t]
  \centering
  \small
  \begin{mathpar}
    \inferrule[Initiator]
    { \HMQVCTX \\
      \hl{\hmqvPred{\varphi}{\rho}} \\
      \hmqvKey{p_i} \\
      \public{P_r} }
    { {\begin{array}{l}
        \{\, \hl{R \land \forall x_i\,X_r.\;
          \termToken{X_i}{(\top \setminus \tf{hmqv})} \Rrightarrow_\top
          \varphi\;s\;{\Resp} \ast \psi\;s} \,\} \\
        \quad \INITIATOR\;p_i\;P_i\;P_r \\
        \{\, r.\; (r = {\None} \ast \hl{R}) \lor
          \exists x_i\,X_r.\; r = \Some\,k \ast
          \Session{\rho}{\Init}{s} \ast \hl{\psi\;s} \ast
          (\hmqvCompromised{\Init}{s} \lor \hl{\varphi\;s\;\Init}) \,\}
      \end{array}} }
  \end{mathpar}
  \begin{mathpar}
    \inferrule[SessionRelease]
    { \Session{\rho}{a}{s} \\
      \later \always \rho\;s }
    { \public{k} }

    \inferrule[SessionOk]
    { \Session{\rho}{a}{s} \\
      \neg \hmqvCompromised{a}{s} \\
      \public{k} }
    { \later \later \always \rho\;s }

    \inferrule[SessionCases]
    { \Session{\rho}{a}{s} }
    { \hmqvCompromised{a}{s} \lor \always \neg \hmqvCompromised{a}{s} }

    \inferrule[SecretSession]
    { \Session{\rho}{a}{s} \\
      P_{b} = g^{p} \\
      \hmqvKey{p} \\
      \secret{p} }
    { \exceptzero \always \neg \hmqvCompromised{a}{s} }

    \inferrule[SessionCompromised]
    { \Session{\rho}{a}{s} \\
      \hmqvCompromised{a}{s} \\
      P_{b} = g^{p} \\
      \hmqvKey{p} }
    { \public{k} \ast \exceptzero \public{p} }
  \end{mathpar}
  \caption{Specification for the HMQV initiator (top) and selected properties of
    sessions (bottom).  The highlighted formulas pertain to the authentication
    guarantees of the protocol.  The initiator's session is
    $s = (P_i, P_r, X_i, X_r, \sigma)$, where $P_i = g^{p_i}$, $X_i = g^{x_i}$,
    $\sigma = \sigma_i(p_i, x_i, P_r, X_r)$, and its key is
    $k = \deriveKey{(H(\tf{key},\sigma))}$.  A role $a$ is either $\Init$ or
    $\Resp$, $b$ is the opposite role, and $P_a$ and $X_a$ are the long-term and
    ephemeral public keys of role $a$ in $s$.  In the rules, the premises are
    separating conjuncts.  Readers who are unfamiliar with Iris may ignore the
    $\later$ and $\exceptzero$ modalities, which are required to guarantee the
    soundness of the logic, but do not play a major role in what follows.}
  \label{fig:hmqv-logical-spec}
\end{figure*}

\Cref{fig:hmqv-logical-spec} shows the specification for the initiator.  The
highlighted formulas describe the authenticity guarantees of the protocol; we
cover them last, since that is where Cryptis specifications differ the most
from more traditional verification tools.  The specification assumes that the
hash predicates of the authenticators and of the session key have been suitably
initialized ($\HMQVCTX$), that the initiator's long-term private key $p_i$ is a
valid HMQV private key, and that the responder's long-term public key $P_r$ is
public.  If the protocol terminates successfully, it returns a session key $k$,
computed from the keying material recorded in a \emph{session} object $s$.

\subsubsection{Secrecy}
The assertion $\Session{\rho}{\Init}{s}$ describes the secrecy of $k$ from the
point of view of the initiator.  The \emph{release condition} $\rho$ is a
predicate on sessions that the user chooses when setting up the protocol, by
means of the assumption $\hmqvPred{\varphi}{\rho}$.  Once $\rho\;s$ holds, the
session key can be leaked (\textsc{SessionRelease}); for instance, a user could
release the key after the session ends, to model the leakage of old session
keys.  As shown in the \textsc{SessionOk} rule, the release condition is also
necessary for the session key to be public, provided that we can rule out the
possibility of an \emph{early compromise}. The predicate
$\hmqvCompromised{a}{s}$ states that $s$ was established against a party
controlled by the attacker; thus, the premise $\neg \hmqvCompromised{a}{s}$
requires us to rule out this case.  This can be done with the
\textsc{SecretSession} rule, provided that we can guarantee that the peer's
private key $p$ is a valid HMQV key and still secret.  The Cryptis predicate
$\secret{p}$ is a resource that guarantees that $p$ is not yet leaked, but could
be in the future.  Note that the conclusion allows us to rule out a compromise
\emph{forever}, thanks to the persistence modality $\always$.  Thus, the
\textsc{SecretSession} rule embodies simultaneously the \emph{forward secrecy}
and the \emph{key compromise impersonation (KCI) resistance} guarantees of the
HMQV protocol: if we authenticated with an honest peer $b$, the session key will
remain secret until it is explicitly released, even if our own long-term key is
compromised.  Since the session key uniquely determines the peer's identity
(\Cref{lem:hmqv-injectivity}), this also means that we cannot be tricked into
believing that we are talking to $b$.  Conversely, the
\textsc{SessionCompromised} rule says that, if a session was compromised, then
both the peer's private key and the session key must be known to the attacker.
Whether a session is compromised is settled when it is established, so we can
always reason by cases on it (\textsc{SessionCases}).

\subsubsection{Authentication}
In traditional symbolic verification tools, such as ProVerif or Tamarin,
authentication is formalized as an \emph{agreement property}~\cite{Lowe97a}. The
idea is to instrument the model of the protocol with events that describe the
state or belief of different agents during its execution.  Agreement properties
say that these events must correspond to each other; for example, if a responder
Bob emits an event stating that it was contacted by an initiator Alice, then
Alice must have emitted an earlier event stating its intention to talk to Bob.
Cryptis advocates for a different style of specification, where authentication
is formalized as providing separation-logic resources that allow agents to
coordinate their actions.  While more abstract, this style allows us to reuse a
protocol proof to reason about the correctness of a larger system that uses the
protocol; for example, a database server that uses authenticated connections to
talk to its clients~\cite{AmorimAG26}.

For HMQV, we formalize this by parameterizing the protocol by a \emph{rendezvous
  predicate} $\varphi$, which describes the resources that the parties exchange
when they authenticate. In a session $s$, the initiator gives
$\varphi\;s\;\Resp$ to the responder, and receives $\varphi\;s\;\Init$ in
return.  The initiator produces its share by running a \emph{hook} supplied by
the caller in the precondition, which consumes token resources associated with
the initiator's public ephemeral key.  The hook runs right before the initiator
sends its authenticator, once the session $s$ is determined; besides
$\varphi\;s\;\Resp$, it produces a resource $\psi\;s$ that is returned to the
caller.  The hook can also attach ghost state to the session, through the token
of $X_i$, minus the part that the protocol reserves for itself.  The predicate
$R$ is a \emph{failure} predicate that the initiator gets to keep if
authentication fails.  Once the responder's authenticator checks out, the
initiator obtains $\varphi\;s\;\Init$, unless the session is compromised.  Since
the session cannot be compromised while the responder's long-term key is secret,
this guarantees that the initiator was talking to the responder.

\subsubsection{Proving the Specification}
The proof of the HMQV initiator and responder is about 2k lines of code.  It
uses a similar strategy to other Cryptis authentication proofs, combined with
the lemmas of \Cref{sec:hmqv-pure,sec:hmqv-secrecy}: we attach hash
predicates to the authenticator messages of the protocol to describe which
properties must hold true of an honest key.  In particular, the predicate
guarantees that $x_b$ and $p_b$, the two private keys of the party who sent the
authenticator, must differ, and that $x_b$ cannot occur as a variable in the
denominator of $\log_g X_a$, where $X_a$ is the ephemeral key sent by the other
party.  These conditions can be satisfied when $x_b$ is generated: it is
different from pre-existing terms and it cannot appear as a variable of
$\log_g X_a$ because $X_a$ is public, which forces such a variable to be public
as well.

When a party accepts an authenticator, it learns that either
the HMQV secret was public, indicating that a compromise occurred, or that the
hash predicate holds, allowing it to establish the guarantees for the honest
case.  In the honest case, we prove that, under the conditions guaranteed by the
hash predicate, the long-term public key $P_a'$ that the sender of the
authenticator accepted for its peer is different from 1, which allows us to
apply \Cref{lem:hmqv-injectivity} to argue that all keys are the same.  We
employ the \emph{escrow pattern}~\cite{AmorimAG26,TuronVD14,KaiserDDLV17}, which
makes it possible to use a persistent hash predicate for an agent to trade
part of its ephemeral key token for the rendezvous resource sent by the
other party.

\subsection{Game-Based Specifications}
\label{sec:hmqv-games}

To show that these specifications are meaningful, we use them to verify that the
protocol withstands several symbolic security games.  In each game, the parties
generate their long-term keys, publish the corresponding public keys, and run
sessions over the network controlled by the attacker.  The game contains
assertions that describe security guarantees; for example, we check whether the
attacker has learned a session key by asking it to produce a guess and asserting
that this guess is not equal to the true session key.  We use the logical
specifications of \Cref{sec:hmqv-logical} and the Cryptis program logic to prove
that the games satisfy a trivial postcondition.  By the adequacy theorem of
Cryptis, this guarantees that no assertion fails.  We now describe each game and
how it uses the logical specifications.  Unless otherwise noted, the parties run
an unbounded number of sessions in parallel, the release condition $\rho$ is
false, and the rendezvous predicate $\varphi$ is true.

\subsubsection{Forward Secrecy}
An initiator and a responder run sessions with each other, while a third thread
may leak both of their long-term private keys at any point.  Before leaking
them, this thread sets a shared flag to signal the compromise.  Whenever a party
completes a session before the flag is set, it waits for the leak and then asks
the attacker to guess the session key, failing if the guess is right.  We
impose an Iris invariant stating that the long-term private keys remain secret
as long as the flag is not set.  This allows us to apply the
\textsc{SecretSession} rule when a session completes, proving that the session
is not compromised and never will be.  By \textsc{SessionOk}, its key cannot be
equal to any public term that comes out of the network, since $\rho$ is false;
hence, the guess is wrong even after the long-term keys leak.

\subsubsection{KCI Resistance}
The attacker picks a party $c$ to compromise, either the initiator or the
responder, and learns its long-term private key at the beginning of the game.
The two parties then run one session each, accepting only each other as peers,
and the key returned by $c$ must be unguessable.  Suppose that the attacker
guesses it.  We reason by cases (\textsc{SessionCases}).  If the session of
$c$ is compromised, \textsc{SessionCompromised}
implies that the \emph{peer}'s long-term private key is public, which is
impossible because it never leaks.  Otherwise, \textsc{SessionOk} implies that
$\rho$ holds, which is also impossible.  Note that the argument does not depend
on the long-term key of $c$, which the attacker knows.

\subsubsection{Key Independence}
The initiator and the responder run sessions with each other, and their
long-term keys never leak.  This time, we compromise session keys: whenever the
responder completes a session, it asks the attacker to guess the session key,
and then sends the key over the network.  The game shows that leaking some
session keys does not help the attacker guess the others.  We define $\rho\;s$
to hold once the responder has marked its ephemeral public key $X_r$ in $s$ with
a piece of ghost state.  Marking $X_r$ requires its token, which the responder
obtains through the hook of its specification and keeps until it has checked
the guess.  Thus, while the responder checks the guess, $\rho\;s$ cannot hold,
and \textsc{SessionOk} shows that the guess is wrong.  (As in the KCI game,
we use \textsc{SessionCases} and \textsc{SessionCompromised} to rule out a
compromise, since the initiator's long-term key never leaks.)  Afterwards, the responder marks
$X_r$, which allows it to leak the key by \textsc{SessionRelease}.

\subsubsection{Injective Agreement}
The initiator and the responder run sessions in parallel until the attacker
tells them to stop, and their long-term keys never leak.  The initiator connects
to whatever identity the attacker names, and the responder answers whatever
identity the request claims, but the game only checks the sessions that they run
with each other.  The initiator records the keys of its completed sessions, and
the responder records the key of each session that it answers, noting whether
the initiator confirmed it.  At the end, we check (1) that every session key
that the initiator computes was accepted by the responder; (2) that every
session key that the responder sees confirmed was also computed by the
initiator; and (3) that no party confirmed two different sessions with the same
key.  Here, we use a non-trivial $\varphi$ that lets each party commit to the
keys of its sessions in a ghost ledger.  Every session key in the ledger carries
a token corresponding to the party's ephemeral public key.  Because a session
key exchanged by honest participants uniquely determines these ephemeral keys,
and because tokens are exclusively owned, this guarantees that no two sessions
share a key.

\section{Case Study: OPAQUE}
\label{sec:opaque}

We now turn our attention to the OPAQUE protocol of \Cref{sec:opaque-bg}.  We
modeled this protocol in the Cryptis programming language in about a hundred
lines of code.  The model follows the original OPAQUE paper~\cite[Fig.
12]{JareckiKX18} and includes the client and server authentication functions, as
well as the server function for registering a new client.  We assume that the
password reaches the server over a secure channel during registration, which we
model by running $\MAKEFILE$ on the server with the password as an argument.
Our model has a few differences with respect to the original paper; notably, it
does not include the session identifiers $\mathit{sid}$ and $\mathit{ssid}$
(which are needed to model the protocol in the Universal Composability
framework) and does not include certain group membership checks that Cryptis
does not currently support.  As in HMQV, all hashes carry distinct tags, which we omit below.  Since
OPAQUE builds upon HMQV, we focus on the parts of the protocol that have not
been discussed yet.

\subsection{Logical Specifications}

The logical specifications for OPAQUE mimic those of HMQV.  The main difference
is the compromise model.  In HMQV, we assume that long-term private keys and
session keys can be compromised.  In OPAQUE, the long-term private keys are
stored in the server's password file, and the client does not have direct access
to them.  Moreover, the client's private key is stored in encrypted form. Thus,
the long-term secrets are the client's password $pw$ and the server's password
file.  These changes are reflected in \Cref{fig:opaque-logical-spec}, which
adapts the reasoning rules for compromise in \Cref{fig:hmqv-logical-spec}.
Sessions are now indexed by the password $pw$, and, as before, the client plays
the role $\Init$ and the server the role $\Resp$.  The rules
\textsc{SessionRelease}, \textsc{SessionOk} and \textsc{SessionCases} carry
over systematically, with sessions indexed by $pw$; the figure only shows the
rules that change, which describe when a session can be compromised.  These
rules differ for the two roles.  A server session can only be compromised if the password leaks,
because the client's private key is encrypted under the OPRF result $rw$,
which cannot be computed without $pw$.  A client session, on the other hand,
can also be compromised if the attacker can impersonate the server
($\impersonable{pw}$): if the file is stolen, the attacker learns the server's
private keys.  The predicate $\impersonable{pw}$ also holds if the attacker
evaluated the OPRF at $pw$ with the help of the oracle of the offline-guessing
game (\Cref{sec:offline-guessing-game}), which lets it answer the client with
an OPRF key and an envelope of its own.  The resource $\fileSecret{pw}$ rules
this out: it is a token held by whoever decides when the file is stolen and
whether the oracle is enabled.

\begin{figure*}[t]
  \centering
  \small
  \begin{mathpar}
    \inferrule[SecretServerSession]
    { \opSession{pw}{\rho}{\Resp}{s} \\
      \secret{pw} }
    { \exceptzero \always \neg \hmqvCompromised{\Resp}{s} }

    \inferrule[SecretClientSession]
    { \opSession{pw}{\rho}{\Init}{s} \\
      \secret{pw} \\
      \fileSecret{pw} }
    { \exceptzero \always \neg \hmqvCompromised{\Init}{s} }

    \inferrule[SessionCompromised]
    { \opSession{pw}{\rho}{a}{s} \\
      \hmqvCompromised{a}{s} }
    { \public{k} \ast
      (\public{pw} \lor (a = \Init \ast \impersonable{pw})) }
  \end{mathpar}
  \caption{OPAQUE compromise model (select rules).  The predicates are analogous
    to those of \Cref{fig:hmqv-logical-spec}, but sessions are indexed by the
    client's password $pw$.  The client plays the role $\Init$ and the server
    the role $\Resp$, and $k$ is the session key $SK$ of $s$.  The predicate
    $\impersonable{pw}$ holds if the server's file was stolen or the attacker
    evaluated the OPRF at $pw$, and $\fileSecret{pw}$ is a token that rules this
    out.}
  \label{fig:opaque-logical-spec}
\end{figure*}

The proof of these specifications is similar to those for HMQV and reuses the
results established in \Cref{sec:hmqv}; we just need to adapt the secrecy levels
associated with the session key to reflect the new compromise model.  An
additional complication is that we need to guarantee that the OPAQUE server can
send the blinded factor $\beta = \alpha^{k_s}$ in plaintext without breaking the
protocol's security, even though it knows nothing about $\alpha$.  We solve this
issue as follows.  First, we generate $k_s$ so that $\expPred{k_s}{t}$ holds
precisely when $t$ is of the form $b^x$, where $b$ is a Diffie--Hellman atom such
that $\ownGhost{pw}{\authfrag \{b\}}$ holds.  Intuitively, this \emph{ghost
  state} assertion records which base elements $b$ have been associated with the
user's password $pw$ and can be defined using standard Iris constructions in
Cryptis using term tokens~\cite{AmorimAG26}.  The server has authority over this
ghost state, so it has the power to add all the bases of the DH factors of
$\alpha$ into it.  Since $\alpha$ comes from the network, these factors are
public, so we can use \Cref{lem:public:exp-consent} to prove that $\beta$ is
public as well and can be safely sent through the network.  In a normal protocol
flow, when $\beta$ is indeed $H(pw)^{r k_s}$, the equational laws of Cryptis
terms guarantee that $\beta^{r^{-1}}$ is identical to $H(pw)^{k_s}$, so that the
client recomputes the same key $rw$ as the server did at registration.  Of
course, the client has no way of knowing whether $\beta$ was produced by the
server, and the proofs do not assume so.

\subsection{Game-Based Specifications}
\label{sec:opaque-games}

Because their specifications are so similar, we were able to easily port the
HMQV games of \Cref{sec:hmqv-games} and show that they are also secure for
OPAQUE.  The main adaptations concern the long-term secrets, which are now the
client's password and the server's password file.  The forward-secrecy and
key-independence games stay essentially the same. In the KCI game, the file
always leaks, and only the server's session key must remain unguessable.  KCI
resistance does not hold in the event of a password compromise because that
allows an attacker to impersonate the server to the client, by answering with an
OPRF key and an envelope of its own.  Accordingly, \textsc{SessionCompromised}
allows client sessions, but not server sessions, to be compromised when the file
is stolen.

In the agreement game, the server has two registered users: the honest client
and a user whose password is given to the attacker.  The game only checks the
sessions between the server and the honest client.  Finally, the server's first
step reads the password file and updates the logs that $\expPred{k_s}{(-)}$
relies on, so the games that run server sessions in parallel perform this step
under a lock; the rest of each session runs concurrently.

We also verified two OPAQUE-specific games.

\subsubsection{Offline Guessing}
\label{sec:offline-guessing-game}

The symbolic model cannot represent guessing directly, since a fresh term is
guaranteed to be different from any other term.  Prior work phrases resistance
to guessing as an equivalence property, which Cryptis cannot express
(\Cref{sec:related-work}), so we use the following game instead.  We set up an honest
client and a server as before and let them run an arbitrary number of sessions.
In addition to controlling the network, the attacker can query an \emph{OPRF
  oracle}, which has access to a dictionary of passwords that includes any term
chosen by the attacker as well as the user's password.  Given some OPRF key $k$,
the oracle outputs $F_k(p)$ for all passwords in the dictionary.  At some point,
the server's password file leaks and the attacker is not allowed to query the
oracle anymore.  We show that even after the leak the attacker cannot guess the
password or even the envelope key derived from the password.  To allow
expressing this game, we use a non-trivial hash predicate to compute the
OPRF: we allow $F_k(pw)$ to be public even when $pw$ is not, provided that
$k \neq k_s$.  Our logical specifications allow us to enable or disable this
behavior per password $pw$ based on its ghost metadata.  We leave this behavior
disabled for the other games, since it would allow the attacker to impersonate
the server to the client.  Intuitively, this means that OPAQUE is vulnerable to server
impersonation if the attacker is allowed to perform online guessing.  Christian
et al.~\cite{ChristianGAZ26} call such attacks \emph{reverse online guessing}
and argue that they pose a distinct risk, because existing defenses against
online guessing focus on attackers that impersonate the client.

\subsubsection{OPRF Evaluation}
\label{sec:oprf-evaluation-game}

In a similar vein, we can show that the attacker cannot evaluate the server's
true OPRF on its own.  We let honest agents run some arbitrary number of OPAQUE
sessions.  After the agents stop, the game hands some fresh value $p$ to the
attacker and asks if it can guess the result $F_{k_s}(p)$ without interacting
with the server or having access to the password file.  To prove that the guess
fails, it suffices to show that $F_{k_s}(p)$ cannot be public.  The OPRF hash
predicate implies that this is only possible if $H(p)^{k_s}$ is public, which,
in turn, is only possible if $H(p)$ was included in a previous authentication
request to the server, thanks to the use of ghost state in $\expPred{k_s}{(-)}$
to track which blinded values have been received.  Since $p$ was freshly
generated, this is impossible.  We could not prove the variant where the challenge is the real password $pw$:
once $pw$ leaks, Cryptis cannot guarantee that the blinding factor $r$ of the
requests $H(pw)^r$ stays secret, and $r$ would let the attacker unblind
$H(pw)^{rk_s}$.

\section{Implementation and Evaluation}
\label{sec:implementation}

Our initial goal was simply to extend Cryptis with multiplicative inverses,
which was enough to implement the OPRF scheme used in OPAQUE and verify that
protocol using a modified key-exchange formula.  We completed this first phase
of our development in the span of several months by manually extending the
Cryptis code base.  We added the remaining features using a few person-months of
work by delegating most of the implementation and proofs to a coding agent.
This work was conducted mostly on Claude Code with various versions of the Opus
model.  During this second phase, most of our time was spent reviewing the
generated code and guiding the model to make it cleaner and more understandable.

\Cref{tab:cryptis-stats} shows some statistics about our development, split
across four components. The core Cryptis library includes the new algebra
libraries, the definition of the term datatype and associated lemmas, the
implementation of term functions in the underlying object language, and the
definition of the $\PUBLIC$ predicate.  The HMQV and OPAQUE components refer to
the new case studies.  The ``Shared code'' portion refers to support code that
is used to verify the case studies, such as generic results about agreement
games.

The ``New'' column counts how many lines in each component were added to the
original Cryptis development during this work.  We computed this figure by
tracing back each line in the repository to its original commit, while ignoring
changes introduced by unrelated patches pulled from upstream or from before our
development started.  We ignored white-space changes and line moves.  In the
core library, the additions are rather evenly split between the general algebra
libraries and the Cryptis-specific results.  The case studies are around 3k
lines of code each, comprising about 100 lines of implementation code in
HeapLang and the rest for specifications and proofs. (The OPAQUE ``New'' count
differs from the total size because of minor refactoring steps that moved code
that already existed.)
The last three columns report the cost of checking the entire development,
measured in execution time and peak memory consumption.  We see that the cost is
modest, requiring a few minutes of wall-clock time and a few gigabytes of
memory.  The check time is slightly higher than the figures reported in the
original Cryptis work~\cite{AmorimAG26}, which, we believe, is due to the
complexity of reasoning about the algebraic properties and safety conditions of
the new operations.
We measured these figures on a KVM virtual machine with 4 virtual cores of an
AMD EPYC 7552 processor and 19~GiB of RAM, running Ubuntu 24.04 (Linux 7.0) and
Rocq 9.2, building the development from scratch with 4 parallel compilation
jobs.

We have not attempted to run a systematic evaluation of the cost of running
Claude to generate the code for this project. To give a rough idea, we
classified all the commits in our development branch and estimate that roughly
400 of them were connected to this work.  Of these, we believe that something
between 50\% and 75\% were assisted by a coding agent.  In our experience, each
such commit takes about 10 minutes to an hour of agent work, usually with
``high'' or ``max'' effort, with a few requests spanning several hours.  Token
usage was not a limiting factor: we never went over the budget.

To contextualize these results, we attempted to verify similar code using
Tamarin~\cite{MeierSCB13}.  We used Claude Code to generate Tamarin models of
the OPAQUE protocol.  As of version 1.12, Tamarin supports
Diffie--Hellman exponentiation and exponent multiplication and
inverses~\cite{SchmidtMCB12}, but not addition, opposites, or Diffie--Hellman
multiplication.  Therefore, we replaced the HMQV key-exchange formula of OPAQUE
with 3DH, which is less efficient, but which can be expressed with the
operations Tamarin has and offers similar guarantees.  We generated two versions
of the model.  One version uses the OPRF formula of \Cref{sec:oprf}, based on
exponentiation and inverses, whereas another version uses an abstract OPRF.  In
the latter version, we declare an opaque binary function symbol $\cf{oprf}$,
along with a single equation
\[ \cf{unblind}(\cf{eval}(k, \cf{blind}(x, r)), r) = \cf{oprf}(k, x). \] In the
concrete model, $\cf{blind}(x, r) = H(x)^r$, $\cf{eval}(k, \alpha) = \alpha^k$
and $\cf{unblind}(\beta, r) = \beta^{1/r}$.  We attempted to check security
properties that express similar guarantees to those covered by our games, but
stated in Tamarin's property language rather than Cryptis assertions.  We did not
attempt to check offline guessing resistance because we did not find a good
replacement for our game that Tamarin could express.

\newcommand*{\tamarinMemoryCap}{16\,GiB}
\newcommand*{\tamarinTimeLimit}{30\,min}

\Cref{tab:tamarin-results} shows the results of our experiment, run under the
same setup we used for the Cryptis build, capped at 16~GiB of memory.  The
\texttt{executable} lemma checks that the protocol can be run to completion,
whereas the other lemmas refer to various secrecy and injective agreement goals
stated from the perspective of the client and the server, to key independence
(with session keys revealed), and to the attacker's inability to evaluate the
server's OPRF (with \texttt{oprf\_reachable} checking that it can
when it queries the server). We see that with an
abstract OPRF, Tamarin can easily prove all desired security properties, using
much less time and memory than our Cryptis analogues.  However, when using the
concrete OPRF, Tamarin is unable to prove any of the properties under our memory
cap.  This gap suggests that the complex equational properties of exponent
inverses are responsible for the scalability issues we observed.

\begin{table}[t]
  {\setlength{\tabcolsep}{4pt}
\begin{tabular}{lrrrrrr}
  \hline
  & Files & Lines & New & Build & CPU & Memory \\
  & & & & (min) & (min) & (GiB) \\
  \hline
  Core library & 56 & 24{,}319 & 19{,}195 & 4.2 & 6.7 & 2.9 \\
  \quad generic algebra & 16 & 11{,}122 & 11{,}027 & 1.8 & 2.9 & 2.1 \\
  \quad terms and logic & 40 & 13{,}197 & 8{,}168 & 2.4 & 3.8 & 2.9 \\
  HMQV & 11 & 3{,}299 & 3{,}299 & 1.2 & 2.4 & 3.5 \\
  \quad implementation & 1 & 96 & 96 & 0.1 & 0.0 & 0.8 \\
  \quad specs \& proofs & 10 & 3{,}203 & 3{,}203 & 1.1 & 2.4 & 3.5 \\
  \qquad logical & 6 & 2{,}169 & 2{,}169 & 0.6 & 0.9 & 1.8 \\
  \qquad game-based & 4 & 1{,}034 & 1{,}034 & 0.5 & 1.5 & 3.5 \\
  OPAQUE & 13 & 3{,}245 & 3{,}239 & 2.5 & 5.2 & 3.7 \\
  \quad implementation & 1 & 133 & 131 & 0.1 & 0.1 & 0.8 \\
  \quad specs \& proofs & 12 & 3{,}112 & 3{,}108 & 2.5 & 5.2 & 3.7 \\
  \qquad logical & 5 & 1{,}503 & 1{,}499 & 1.3 & 2.3 & 2.6 \\
  \qquad game-based & 7 & 1{,}609 & 1{,}609 & 1.2 & 2.9 & 3.7 \\
  Shared code & 10 & 1{,}294 & 641 & 0.7 & 1.4 & 3.2 \\
  \quad implementation & 2 & 121 & 6 & 0.0 & 0.1 & 1.5 \\
  \quad proofs & 8 & 1{,}173 & 635 & 0.6 & 1.3 & 3.2 \\
  \hline
  Total & 90 & 32{,}157 & 26{,}374 & 8.5 & 15.7 & 3.7 \\
  \hline
\end{tabular}}
\par\smallskip
{\footnotesize New: lines last changed after 2025-09-09, when the core library had 9{,}916 lines. Build: wall-clock time with 4 jobs; CPU: total compilation time; Memory: peak of all jobs.\par}

  \caption{Cryptis statistics.}
  \label{tab:cryptis-stats}
\end{table}

\begin{table}[t]
  \begin{tabular}{llrrr}
  \hline
  Lemma & Result & Steps & Time & Memory \\
  \hline
  \multicolumn{5}{l}{\textbf{OPAQUE-3DH (abstract OPRF)}} \\
  \texttt{executable} & verified & 13 & 21\,s & 360\,MiB \\
  \texttt{client\_secrecy} & verified & 121 & 26\,s & 239\,MiB \\
  \texttt{server\_secrecy} & verified & 25 & 14\,s & 116\,MiB \\
  \texttt{server\_secrecy\_kci} & verified & 27 & 15\,s & 112\,MiB \\
  \texttt{key\_independence} & verified & 25 & 19\,s & 116\,MiB \\
  \texttt{client\_agreement} & verified & 116 & 40\,s & 224\,MiB \\
  \texttt{server\_agreement} & verified & 23 & 26\,s & 107\,MiB \\
  \texttt{oprf\_evaluation} & verified & 6 & 22\,s & 108\,MiB \\
  \texttt{oprf\_reachable} & verified & 7 & 24\,s & 121\,MiB \\
  \hline
  \multicolumn{5}{l}{\textbf{OPAQUE-3DH (DH OPRF)}} \\
  \texttt{executable} & OOM & -- & 4.1\,min & $>$16\,GiB \\
  \texttt{client\_secrecy} & OOM & -- & 7.5\,min & $>$16\,GiB \\
  \texttt{server\_secrecy} & OOM & -- & 6.5\,min & $>$16\,GiB \\
  \texttt{server\_secrecy\_kci} & OOM & -- & 6.7\,min & $>$16\,GiB \\
  \texttt{key\_independence} & OOM & -- & 6.9\,min & $>$16\,GiB \\
  \texttt{client\_agreement} & OOM & -- & 4.4\,min & $>$16\,GiB \\
  \texttt{server\_agreement} & OOM & -- & 4.5\,min & $>$16\,GiB \\
  \texttt{oprf\_evaluation} & OOM & -- & 2.2\,min & $>$16\,GiB \\
  \texttt{oprf\_reachable} & OOM & -- & 2.4\,min & $>$16\,GiB \\
  \hline
  \multicolumn{5}{l}{\footnotesize Memory cap 16\,GiB, time limit 30\,min per lemma.} \\
  \multicolumn{5}{l}{\footnotesize OOM: out of memory.} \\
\end{tabular}

  \caption{Tamarin results.}
  \label{tab:tamarin-results}
\end{table}

\subsubsection*{Discussion}
Naturally, our evaluation leaves several questions open.  On the one hand, it
would be interesting to measure the cost of AI-assisted proof development in
Cryptis in a more systematic way.  On the other hand, we should evaluate how
well Tamarin would fare with a hand-written model running with more
computational resources, especially given how cost-intensive AI agents are.

Nonetheless, we believe that these results give a preliminary idea of the
relative benefits of both approaches.  Cryptis proofs can be checked with modest
resources and can be reused in other general-purpose program-verification
tasks~\cite{AmorimAG26}.  However, they currently need to be written by hand or
generated with advanced AI models, which can be costly.  Tamarin is very
efficient at checking some protocols in a push-button fashion, but does not
allow the same type of proof reuse and can run into scalability issues when
protocols become larger or use more complex primitives.

\section{Related Work}
\label{sec:related-work}

\subsubsection*{Symbolic Protocol Analysis}

Symbolic protocol analyzers such as ProVerif~\cite{Blanchet01} and
Tamarin~\cite{MeierSCB13} allow users to add new term operations with associated
equations in a quite general way.  These equations can be analyzed
algorithmically provided that they are well-behaved when seen as rewriting
systems (for example, if they satisfy the finite variant property).
Unfortunately, Diffie--Hellman operations violate these conditions and must be
handled in a specialized way.  As of today, ProVerif does not support
Diffie--Hellman exponentiation.  Tamarin has supported Diffie--Hellman
exponentiation, as well as multiplication and inverses on exponents, for quite
some time~\cite{SchmidtMCB12}.  A recent pre-print by Giampietro et
al.~\cite{GiampietroSB26} claims to have added support for field operations on
exponents as well, using a semi-decision procedure that combines Tamarin's
constraint solving with algebraic equation solving.  Dougherty and
Guttman~\cite{DoughertyG12} extend symbolic protocol analysis to Diffie--Hellman
groups whose exponents form a field, using \emph{indicators} that count how many
times each secret exponent occurs in a message, an invariant similar to our
analysis of the monomials of a term's logarithm
(\Cref{lem:public-exp-get-monomial}); their approach was later partially
automated in the CPSA tool~\cite{LiskovGRRT19}, particularly in the handling of
exponent multiplication.

Despite these developments, we are not aware of symbolic analyzers that can
handle protocols like the ones we analyze here.  The closest analogue is the
work of Giampietro et al. mentioned above~\cite{GiampietroSB26}, which uses an
extended version of Tamarin to rediscover known attacks on the MQV protocol and
proves security properties of the ElGamal asymmetric encryption scheme, in some
cases by guiding the proof search manually. They leave HMQV, whose multipliers
are hashes used as exponents, as future work. By contrast, our extensions can
prove the security of HMQV, but not of ElGamal.  One limitation of their work is
that soundness is conditional: it is only guaranteed when terms queried in
properties do not contain subterms that can be reduced to 1 or 0.  When the
analyzer cannot prove that queried terms satisfy this property, it flags them,
which requires the user to prove on paper that the condition is met.  By
contrast, security proofs in Cryptis require a full formal argument, which must
account for such cases, as in our proofs of \Cref{lem:hmqv-injectivity}.  As we
have seen (\Cref{sec:implementation}), fully automated approaches can have
difficulty analyzing the protocols we verify here, which makes proof checkers an
interesting alternative.

\subsubsection*{Symbolic vs. Concrete Groups}
Like other symbolic tools~\cite{MeierSCB13,Blanchet01}, our model abstracts the
Diffie--Hellman group as a group of prime order.  Cremers and
Jackson~\cite{CremersJ19} show that this abstraction misses attacks that exploit
the structure of the groups used in practice, such as small subgroups and
invalid curve points, and extend Tamarin to model them.  For example,
Menezes~\cite[Section~2.2]{Menezes07} showed that an attacker who uses long-term
and ephemeral keys of small order could recover the long-term private key of an
HMQV peer, unless certain checks are added to the protocol. Our model cannot
express such elements, so our results only apply to implementations that perform
these checks or that use groups of prime order.

\subsubsection*{Guessing in the Symbolic Model}
Prior symbolic treatments of offline guessing model it as an
indistinguishability property: after observing the protocol, the attacker should
not be able to tell whether a candidate value is the password, that is, its
knowledge with the password revealed should be equivalent to its knowledge with
an unrelated fresh value revealed~\cite{CorinDE05,Baudet05,AbadiBW06}.  ProVerif
supports this notion of \emph{weak secrets}~\cite{BlanchetAF08}, and
Parad\v{z}ik and Derek~\cite{ParadzikD22} encode it in multiset rewriting, the
formalism used by Tamarin.  Cryptis, on the other hand, only proves that
programs do not fail assertions, which rules out equivalence properties; our
offline-guessing game (\Cref{sec:offline-guessing-game}) states resistance to
guessing as such an assertion instead.

\subsubsection*{Computational Cryptography}
Though the symbolic model is popular in formal verification, there
is a vast literature on proof assistants and analyzers for the
\emph{computational} model of cryptography, where messages are bitstrings and
programs are probabilistic algorithms~\cite{BarbosaBBBCLP21}.  Works that use
these computational tools tend to focus on verifying cryptographic primitives
and simpler protocols.  However, a recent pre-print introduces
CatCrypt~\cite{Spitters26}, a library for protocol verification in the Lean
proof assistant. CatCrypt contains machine-checked proofs of reference
implementations of various cryptographic protocols, including OPAQUE.  We have
attempted to contact the authors to compare their model against ours, but
have not received a response yet.

\section{Conclusion}
\label{sec:conclusion}

We extended the Cryptis protocol logic with operations for Diffie--Hellman
groups and their fields of exponents.  We gave a sufficient set of proof rules
that determine when such terms can be sent safely over the network, which we
have used to present the first symbolic proofs of security for the HMQV and
OPAQUE protocols. As part of the model of OPAQUE, we proposed a novel
formulation of resistance to offline guessing as a security game that can be
formalized in Cryptis, which does not support equivalence properties.  In future
work, we would like to extend our $\PUBLIC$ predicate further to encompass
protocols that are currently out of reach, such as ElGamal.  Preliminary
experiments with coding agents hinted at a few possibilities, but they led to
overly complex and ad hoc definitions or weak security properties.  We would
also like to conduct a more systematic evaluation of the use of coding agents to
automate protocol proofs in Cryptis, in particular comparing their cost against
the use of traditional automated symbolic analyzers.

\section*{Acknowledgment}
As described in \Cref{sec:operations,sec:implementation}, most code in our
extension and case studies was implemented with the assistance of a coding
agent. We used Anthropic's Claude Code with several models, especially Opus. We
carefully reviewed the generated code to make sure that the specifications were
understandable and that they reflected our intent.  We also used Claude to trim,
edit, and apply minor fixes to the text, to copy experiment results, and to aid
with bibliographical research.

\ifanonymous\else%
  We thank Andrew Cudzinovic for contributing to this work.  This work was
  supported by Grant H98230-21-1-0317 through INSuRE+C and by the National
  Science Foundation under Grant No.~2314323.
\fi

\bibliographystyle{IEEEtran}
\bibliography{refs.bib}

\end{document}